\documentclass[11pt]{article}
\usepackage{amsmath,amsthm,amssymb,amscd}
\usepackage{geometry}
\usepackage{tikz-cd}
\usepackage{booktabs} 
\usepackage{graphicx} 
\usepackage{multirow}
\usepackage{tikz}
\usetikzlibrary{calc,positioning,3d}
\usepackage[normalem]{ulem} 
\usepackage{imakeidx}
\usepackage{makecell}
\usepackage{diagbox}
\usepackage{enumitem}
\makeindex

\usepackage{subcaption}
\usepackage{caption}
\usepackage{longtable}
\usepackage{array}
\usepackage[all]{xy}
\usepackage{hyperref}

\theoremstyle{definition}

\DeclareMathOperator{\im}{im}
\DeclareMathOperator{\rank}{rank}

\title{Local path spectral learning for protein-ligand binding affinity prediction}
		
	\author{Hongsong Feng$^{1}$ and Jian Liu$^2$ \footnote{Corresponding author: Jian Liu (liujian@cqut.edu.cn)}\\		
		$^1$ Department of Mathematics and Statistics,\\
		University of North Carolina at Charlotte, Charlotte, NC 28223, USA\\
		 $^2$ Mathematical Science Research Center, \\ 
	 	Chongqing University of Technology, Chongqing 400054, P. R. China\\
	}
	
	\date{\today}
\begin{document}
	\maketitle 
\begin{abstract}	    
Developing informative molecular representations of protein--ligand interactions is essential for accurate binding affinity prediction and remains a challenging problem in structure-based drug discovery. In this work, we develop a mathematical framework, termed the persistent local path Laplacian (PLPL), that constructs local path complexes from directed molecular graphs across multiple distance thresholds, allowing localized and directional structural relationships to be characterized through spectral information. The resulting multiscale descriptors encode structural and chemical characteristics of protein--ligand interactions and are integrated with machine learning algorithms for binding affinity prediction. We systematically evaluate PLPL on six benchmark datasets, including PDBbind-v2007, PDBbind-v2013, PDBbind-v2016, LBA30, LBA60, and CSAR-NRC-HiQ, where it achieves strong predictive performance that is competitive with or superior to existing approaches, demonstrating the effectiveness of local path spectral representations for protein--ligand binding affinity prediction and highlighting their potential for broader applications in structure-based molecular learning.
 \end{abstract}
	
Keywords: persistent local path Laplacian, protein–ligand binding, topological data analysis, machine learning.     
	
	 \setcounter{page}{1}
	 \newpage	

\section{Introduction}

Accurate prediction of protein--ligand binding affinity is a fundamental problem in structure-based drug discovery, with important applications in virtual screening, lead optimization, and molecular design. Because experimental measurements of binding affinity are often costly and time-consuming, a wide range of computational approaches have been developed to estimate binding strength from molecular structures \cite{lyu2019ultra,kitchen2004docking,pinzi2019molecular,pagadala2017software,wang2015accurate}. Despite substantial progress, achieving accurate and generalizable predictions remains challenging because protein--ligand binding is governed by complex geometric and physicochemical interactions occurring across multiple spatial scales \cite{ballester2010machine,nguyen2019agl}.

A central challenge is therefore the construction of molecular representations that effectively encode these interactions. Traditional scoring functions combine physically or empirically motivated energetic terms, whereas machine-learning approaches learn nonlinear relationships between molecular descriptors and binding affinities. More recently, deep learning and graph neural networks have enabled molecular representations to be learned directly from three-dimensional structures \cite{stepniewska2018development,zhang2023planet,wang2023graphscoredta}. Regardless of the predictive model, performance depends critically on how effectively the underlying representation captures the structural organization of the protein--ligand interface, including local atomic environments, intermolecular contacts, and the spatial organization of neighboring atoms \cite{nguyen2019agl,ouru2026algebraic}.

Topological data analysis (TDA) provides a complementary mathematical framework for constructing molecular representations. Persistent homology characterizes the evolution of topological features across spatial scales and provides multiscale descriptors that are robust to geometric perturbations. Element-specific persistent homology further incorporates chemical information by constructing topological representations for different atom groups \cite{cang2017topologynet,cang2018representability}. Persistent Laplacian methods extend persistent homology by introducing spectral information into multiscale topological representations \cite{meng2021persistent,liu2021persistent,zia2025persistent,liu2026persistentlocal,zia2026psll,liu2023persistent}. The multiplicity of the zero eigenvalue recovers the corresponding Betti number, whereas the positive eigenvalues encode additional geometric and structural information that is not captured by homology alone. Such spectral representations have demonstrated strong performance in protein--ligand binding affinity prediction \cite{meng2021persistent,liu2021persistent,zia2025persistent,liu2026persistentlocal,zia2026psll,liu2023persistent}. These topological approaches have been used to develop reliable predictive models for describing diverse biomolecular interactions, achieving notable successes in applications such as the D3R Grand Challenges \cite{nguyen2020mathdl} and the prediction of dominant SARS-CoV-2 variants \cite{chen2022omicron}.

Many persistent topological and spectral descriptors summarize molecular structures at the level of an entire complex or an element-specific subcomplex. Protein--ligand recognition also depends on the chemical and geometric environments of individual atoms, which vary across the binding interface. In our earlier work, the persistent local Laplacian (PLL) characterized these environments by computing atom-centered spectra on Vietoris--Rips complexes \cite{liu2026persistentlocal}. In this construction, molecular contacts are represented by undirected edges. Other spectral methods incorporate directionality into molecular representations. The persistent directed flag Laplacian (PDFL) orients atomic contacts according to electronegativity and derives spectral descriptors from ordered cliques \cite{zia2025persistent}. TopoFormer uses the persistent topological hyperdigraph Laplacian to characterize higher-order molecular relationships through directed hyperedges across spatial scales \cite{chen2024multiscale}. These studies motivate a question about individual atomic neighborhoods. How can local spectra describe the organization of directed paths around a focal atom and how that organization changes with the distance threshold?

Path topology provides a natural mathematical framework for addressing this question. A path complex represents ordered sequences of vertices connected by successive directed edges, thereby extending topological analysis to directed networks \cite{grigoryan2012homologies,chen2023path}. Path homology and path Laplacians characterize the topological and spectral properties of such directed structures, while the persistent path Laplacian extends this analysis across multiple scales \cite{wang2023persistent}. These approaches, however, primarily characterize the directed network at the level of the full path complex. Consequently, they do not directly describe how directed path structures are organized around a particular vertex, which is especially relevant for molecular systems where the local environment of each atom can contribute differently to molecular recognition.

The local path Laplacian provides a vertex-centered description of directed networks by focusing on a marked vertex or a set of marked vertices and quotienting out path chains that avoid the marked set \cite{liu2026local}. Its kernel recovers local path homology \cite{liu2026local2}, while its positive eigenvalues encode additional information about the organization of directed paths in the surrounding neighborhood. For an individual atom, the degree-zero local path Laplacian characterizes its directed connectivity, whereas the degree-one operator captures higher-order relationships among incident edges through admissible two-step paths. Consequently, two atomic environments with similar direct contacts can exhibit different degree-one spectra when the connectivity among neighboring atoms differs. This property makes local path spectra particularly suitable for describing the heterogeneous and directional organization of molecular interactions.

In this work, we introduce a persistent local path Laplacian (PLPL) framework for protein--ligand binding affinity prediction from three-dimensional structures of bound complexes. PLPL integrates three complementary aspects of molecular structure---locality, directionality, and multiscale organization---within a unified spectral representation. At a sequence of distance thresholds, we construct element-specific directed contact graphs and compute atom-centered \(L_0^{d,d}(v)\) and \(L_1^{d,d}(v)\) local path Laplacian spectra. Spectral statistics are then aggregated across atoms and thresholds to form multiscale descriptors of protein--ligand complexes. 


We combine the resulting PLPL descriptors with gradient-boosted regression and systematically evaluate the framework on several widely used protein--ligand binding affinity benchmarks, including PDBbind v2007, v2013, and v2016, the ATOM3D LBA30 and LBA60 splits, and the independent CSAR-NRC-HiQ test set \cite{liu2015pdb,townshend2020atom3d,dunbar2011csar}. Across these benchmarks, PLPL achieves competitive or superior predictive performance compared with existing approaches, demonstrating the effectiveness and generalizability of local directed path spectral representations for protein--ligand binding affinity prediction. More broadly, the PLPL framework provides a general mathematical approach for characterizing local directed structures in molecular systems and may be extended to other molecular learning problems involving protein--protein and protein--nucleic acid interactions, small molecules, and materials.

\section{Results}

\begin{figure}[!htbp]
    \centering
    \captionsetup{font=small}
    \includegraphics[width=1.0\linewidth]{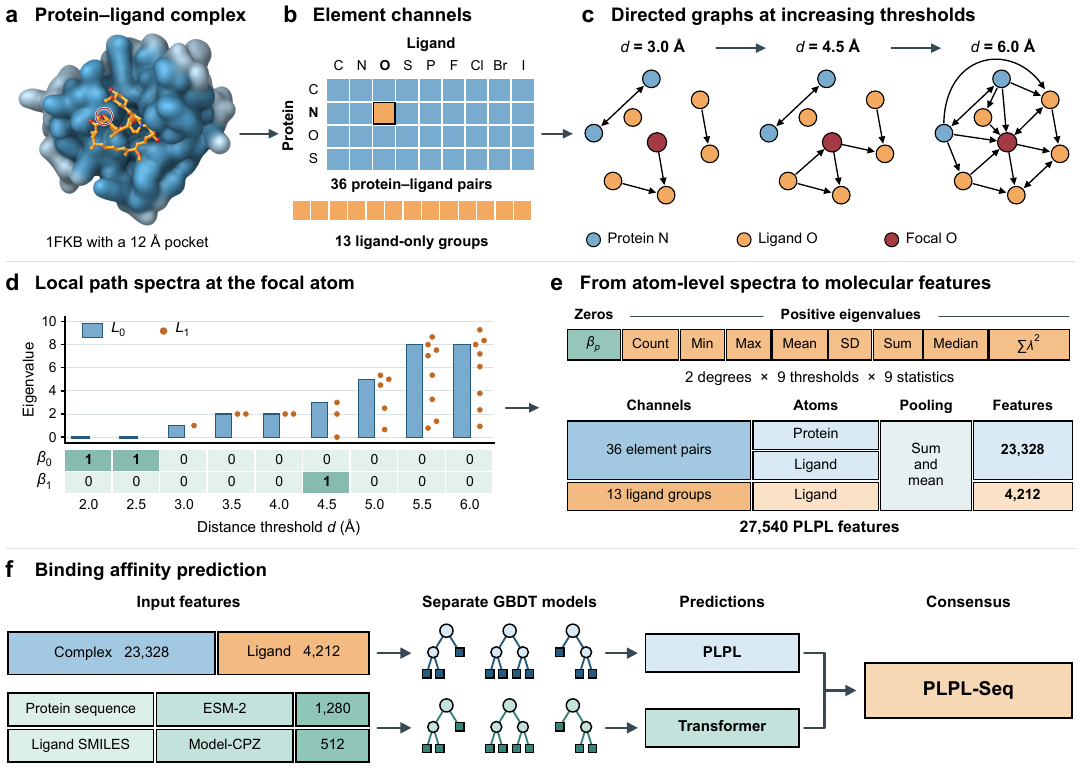}
    \caption{Conceptual diagram of the persistent local path Laplacian (PLPL) platform for protein--ligand binding affinity prediction.  \textbf{a,} PDBbind-v2007 test complex 1FKB. Darker blue marks the protein surface within the \(12~\text{\AA}\) pocket. The circle marks one ligand oxygen O.
    \textbf{b,} The highlighted channel pairs protein nitrogen with ligand oxygen.
    \textbf{c,} Arrows show contacts among O and its seven neighbors at \(6~\text{\AA}\), using the same atoms at all three thresholds. Double-headed arrows indicate both directions.
    \textbf{d,} Local eigenvalues and Betti numbers at O computed on the full channel. Each orange dot represents one \(L_1^{d,d}(v)\) eigenvalue, including multiplicities.
    \textbf{e,} We summarize each spectrum with nine statistics and pool them separately over protein and ligand atoms. SD denotes standard deviation.
    \textbf{f,} Separate gradient boosting decision tree (GBDT) models use PLPL features and Transformer embeddings. PLPL-Seq averages their predictions.}
    \label{Fig:concepts}
\end{figure}

We construct machine learning models for predicting protein--ligand binding affinity using the persistent local path Laplacian (PLPL) framework~\cite{liu2026local}. We construct molecular descriptors with PLPL and use them to train gradient boosting decision tree (GBDT) regressors. The modeling pipeline is illustrated in \autoref{Fig:concepts}. We compare our models with existing predictive models across the benchmark datasets. We evaluate predictive performance using the Pearson correlation coefficient (PCC) and root-mean-square error (RMSE). We train the models ten times using different random seeds and evaluate their performance. Details on the molecular descriptor design and model construction are provided in the \hyperref[sec:method]{Methods} section. 

\subsection{Datasets}

We first evaluate the performance of our machine learning models on three widely used PDBbind datasets: PDBbind v2007, PDBbind v2013, and PDBbind v2016 \cite{liu2015pdb}. These datasets contain experimentally determined three-dimensional structures of protein--ligand complexes together with their corresponding binding affinity measurements, such as dissociation constants ($K_d$), inhibition constants ($K_i$), and Gibbs free energy changes ($\Delta G$).

We also consider two protein--ligand binding affinity benchmarks from ATOM3D, LBA30 and LBA60~\cite{townshend2020atom3d}. Both datasets are derived from the PDBbind v2019 refined set~\cite{liu2015pdb,wang2005pdbbind} and contain complexes with experimentally measured binding affinities. The complexes are partitioned into training, validation, and test sets using protein sequence identity thresholds of 30\% for LBA30 and 60\% for LBA60. The stricter threshold makes LBA30 a more challenging benchmark for assessing generalization to proteins with low sequence similarity to those in the training set. For each benchmark, we train the models on the corresponding training set and evaluate them on the test set.

The Community Structure--Activity Resource (CSAR) provides a benchmark for protein--ligand docking and scoring~\cite{dunbar2011csar}. The two original CSAR-HiQ subsets contained 176 and 167 complexes, respectively. We combine the two CSAR-HiQ subsets and remove complexes also present in PDBbind v2020.  After excluding complexes also present in PDBbind v2020, the remaining 49 CSAR-HiQ complexes were used as an external test set. PDBbind-v2020 serves as the training set in assessing our machine learning models using 49 CSAR-HiQ complexes as the test set. 

\autoref{table:datasets-information} summarizes the numbers of protein--ligand complexes in the benchmark datasets and their splits.


\begin{table}[htb!]
	\small
	\centering
	\begin{tabular}{l|rrrr}
		\hline
		\textbf{Dataset} & \textbf{Total} & \textbf{Training set} & \textbf{Validation set} & \textbf{Test set}\\
		\hline
		PDBbind-v2007 \cite{cheng2009comparative} & 1,300 & 1,105 & -- & 195\\
		PDBbind-v2013 \cite{li2014comparative} & 2,959 & 2,764 & -- & 195\\
		PDBbind-v2016 \cite{su2018comparative} & 4,057 & 3,767 & -- & 290\\
		LBA30 \cite{townshend2020atom3d}& 4,463 & 3,507 & 466 & 490\\
		LBA60 \cite{townshend2020atom3d} & 4,463 & 3,563 & 448 & 452\\
		PDBbind-v2020 \cite{wang2004pdbbind} & 18948 & 18948 & -- & --\\
		CSAR-HiQ (filtered) \cite{dunbar2011csar} & 49 & -- & -- & 49\\
		\hline
	\end{tabular}
	\caption{Total numbers of protein--ligand complexes and sizes of the training, validation, and test sets for each benchmark dataset. Dashes indicate splits that were not used. }
	\label{table:datasets-information}
\end{table}

\subsection{Protein-ligand binding affinity prediction}

\paragraph{PLPL performance on PDBbind datasets} We first test our models on PDBbind-v2007, PDBbind-v2013, and PDBbind-v2016 \cite{liu2015pdb}. As shown in the PLPL column of \autoref{table:Pearson-values-PDBbind}, the average PCC values of the PLPL-based machine learning models over the ten runs for the three datasets are 0.822, 0.798, and 0.852, respectively. In addition, the PLPL model achieves an average PCC value of 0.824 across the three datasets. These high PCC values demonstrate the effectiveness and reliability of the PLPL-based approach for protein–ligand binding affinity prediction. The low RMSE values (in kcal/mol) with an average of 1.867 across the three datasets further confirm the strong predictive performance of our models.

\begin{table}[htbp]
	\centering
	\small
	\begin{tabular}{lccc}
		\hline
		\textbf{Dataset} & \textbf{PLPL} & \textbf{Transformer} & \textbf{PLPL+ Transformer} \\
			& PCC (RMSE) & PCC (RMSE) & PCC (RMSE) \\
		\hline
		PDBbind-v2007 & 0.822 (1.956) & 0.805 (1.964) & \textbf{0.833 (1.904)} \\
		PDBbind-v2013 & 0.798 (1.969) & 0.790 (1.979) & \textbf{0.812 (1.938)} \\
		PDBbind-v2016 & 0.852 (1.677) & 0.839 (1.700) & \textbf{0.862 (1.646)} \\
		\hline
		Average       & 0.824 (1.867) & 0.811 (1.881) & \textbf{0.836 (1.829)} \\
		\hline
	\end{tabular}
	\caption{Binding affinity prediction on the three PDBbind core test sets. Values are reported as PCC (RMSE in kcal/mol) and averaged over ten paired runs with different random seeds. RMSE values are scaled by a factor of 1.3633. PLPL uses persistent local path Laplacian descriptors, and Transformer uses sequence-based representations. PLPL + Transformer denotes PLPL-Seq, the consensus model that averages the predictions of the two models.}
	\label{table:Pearson-values-PDBbind}
\end{table}

To complement the structure-based PLPL models, we use natural language processing (NLP) models to construct sequence-based models for protein--ligand binding affinity prediction. Transformer-based pretrained NLP models generate molecular representations directly from molecular sequences. Specifically, we extract molecular features from protein amino acid sequences using ESM-2~\cite{lin2023evolutionary} and from small-molecule SMILES strings using a small-molecule language model \cite{chen2021extracting}. The details of these two NLP models are provided in the Methods section. The resulting Transformer-based models achieve high predictive performance, with their results on the three datasets reported in the second column of \autoref{table:Pearson-values-PDBbind}. The mean PCC across the three datasets is $0.811$. In comparison, PLPL-based models achieve better performance than the Transformer-based models.

\begin{figure}[!htb]
	\centering
	\captionsetup{font=small}
	\includegraphics[width=\linewidth]{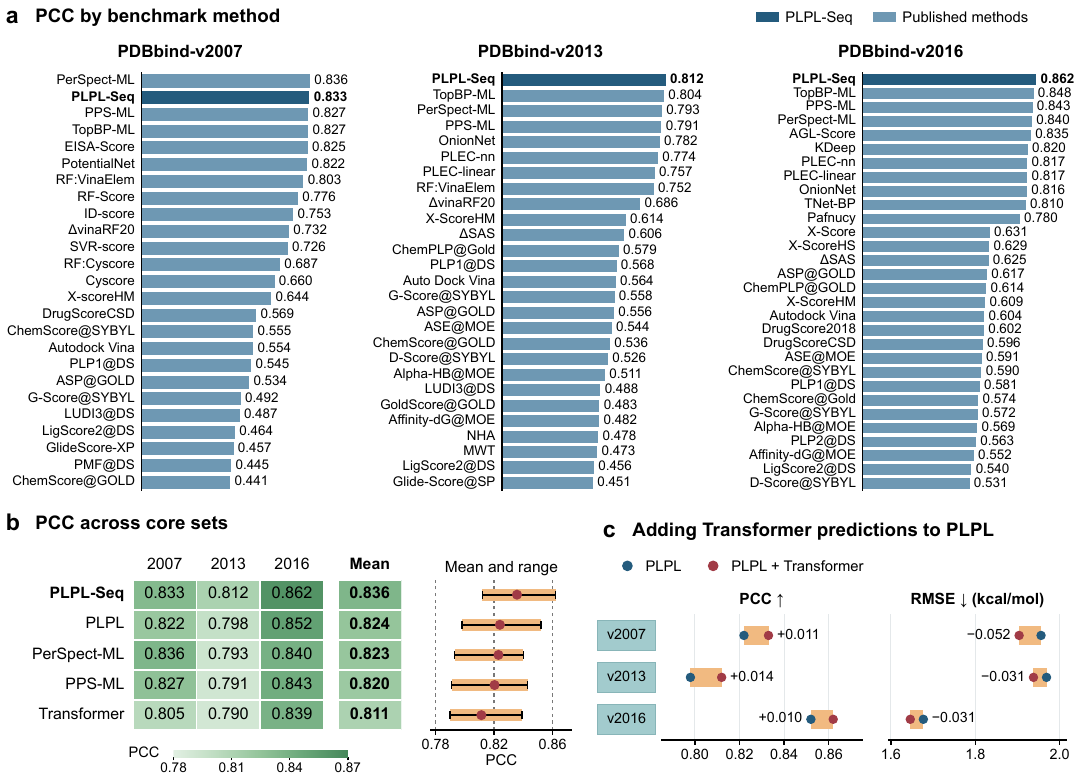}
	\caption{Binding affinity prediction on the PDBbind core sets. Benchmark scores for PLPL, the Transformer and PLPL-Seq are means over ten paired runs. \textbf{a,} Bars are ordered by decreasing PCC within each core set. PLPL-Seq is shown in dark blue and published methods in light blue. All three plots use the same PCC scale from 0 to 1. \textbf{b,} Cells give the core-set PCCs and their equally weighted mean. The adjacent red dots mark those means, and the black lines on orange bands span the observed PCC range across the three sets. \textbf{c,} Blue dots show PLPL alone. Red dots show PLPL-Seq, obtained by averaging the PLPL and Transformer predictions for each complex. The orange segment spans the two scores, and its label gives the signed change from PLPL to PLPL-Seq.}
	\label{fig:pdbbind_results}
\end{figure}

For each complex, we average the binding affinity predictions of the PLPL and the Transformer models to obtain the consensus prediction, PLPL-Seq. Its mean PCC over ten runs is 0.833 on PDBbind-v2007, 0.812 on v2013, and 0.862 on PDBbind-v2016 (\autoref{table:Pearson-values-PDBbind}). \autoref{fig:pdbbind_results}a compares PLPL-Seq with published scoring functions and machine learning models \cite{ballester2010machine,wang2017improving,li2023development}, including methods based on persistent homology \cite{cang2018representability} and persistent spectra \cite{meng2021persistent,liu2023persistent}. On PDBbind-v2007, PLPL-Seq ranks second among the 25 methods shown, 0.003 below PerSpect-ML. On PDBbind-v2013 and PDBbind-v2016, it ranks first among 27 and 30 methods, respectively, with PCC margins of 0.008 and 0.014 over the next-highest score.

\begin{figure}[!htbp]
    \centering
    \captionsetup{font=small}
    \includegraphics[width=\linewidth]{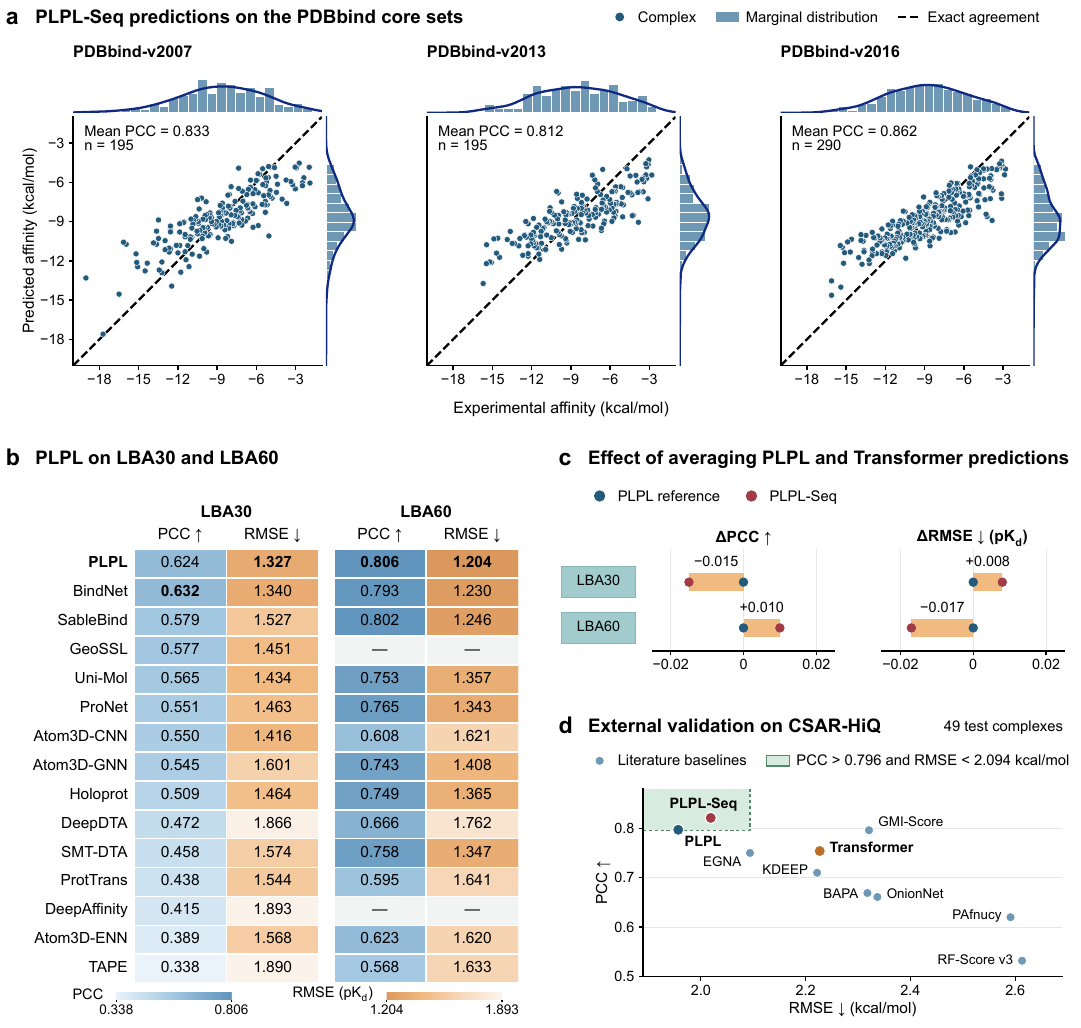}
    \caption{Binding affinity prediction across the PDBbind, ATOM3D and CSAR-HiQ benchmarks. \textbf{a,} Each dark blue point pairs an experimental affinity with a PLPL-Seq prediction for one complex. The dashed line marks exact agreement. Light blue histograms and overlaid density curves show the marginal distributions. PCC is calculated from the plotted pairs. Table~\ref{table:Pearson-values-PDBbind} reports mean PCC over ten runs.
    \textbf{b,} PLPL and published baselines on the LBA sequence-identity splits (Table~S6 in the Supporting Information). Darker blue indicates higher PCC and darker orange indicates lower RMSE. Bold values mark the best reported score in each column. Dashes mark unreported values.
    \textbf{c,} Red dots show changes in PCC and RMSE after averaging PLPL and Transformer predictions (Table~S7 in the Supporting Information). Blue dots mark the PLPL reference at zero.
    \textbf{d,} On 49 CSAR-HiQ complexes, models in the shaded region outperform all seven published baselines (light blue dots, Table~\ref{tab:csar-hiq}) on both metrics.}
    \label{fig:affinity_generalization}
\end{figure}

Giving each core set equal weight yields a mean PCC of 0.836 for PLPL-Seq, followed by 0.824 for PLPL, 0.823 for PerSpect-ML, 0.820 for PPS-ML, and 0.811 for the Transformer (\autoref{fig:pdbbind_results}b). Averaging PLPL and Transformer predictions improves both PCC and RMSE on all three sets (\autoref{table:Pearson-values-PDBbind}). Relative to PLPL alone, PCC increases by 0.011 on v2007, 0.014 on v2013, and 0.010 on v2016. RMSE falls by 0.052, 0.031, and 0.031~kcal/mol, respectively (\autoref{fig:pdbbind_results}c). \autoref{fig:affinity_generalization}a shows the experimental and consensus-predicted affinities for individual complexes.

\paragraph{PLPL performance on LBA30 and LBA60  datasets.} To evaluate generalization to proteins with lower sequence similarity to the training set, we tested PLPL on the ATOM3D LBA30 and LBA60 splits~\cite{townshend2020atom3d}. The splits contain 490 and 452 test complexes at sequence-identity thresholds of 30\% and 60\%, respectively. \autoref{fig:affinity_generalization}b compares PLPL with 14 published baselines across the two splits~\cite{ozturk2018deepdta,rao2019evaluating,elnaggar2021prottrans,townshend2020atom3d,somnath2021multi,wang2022learning,karimi2019deepaffinity,pei2022smt,liu2022molecular,zhou2023uni,feng2023protein,li2025harnessing}.

On LBA30, PLPL achieves the lowest reported RMSE (1.327~$pK_d$) and the second-highest PCC (0.624), behind BindNet (0.632). On LBA60, PLPL has the highest PCC (0.806) and lowest RMSE (1.204~$pK_d$) among the methods in the benchmark comparison. SableBind has the next-highest PCC (0.802), and BindNet has the next-lowest RMSE (1.230~$pK_d$).

In the three-model comparison (Table~S7 in the Supporting Information), the PLPL model achieves RMSEs of 1.328~$pK_d$ on LBA30 and 1.206~$pK_d$ on LBA60. The Transformer alone has PCCs of 0.535 and 0.793 on these splits, respectively. Averaging its predictions with PLPL lowers PCC by 0.015 and raises RMSE by 0.008~$pK_d$ on LBA30. On LBA60, averaging raises PCC by 0.010 and lowers RMSE by 0.017~$pK_d$, giving PLPL-Seq a PCC of 0.816 and an RMSE of 1.189~$pK_d$ (\autoref{fig:affinity_generalization}c).

PLPL-Seq performs worse than PLPL alone on the LBA30 split. The LBA30 split is more challenging than LBA60 because it imposes a lower sequence-identity threshold, thereby requiring stronger generalization across proteins with lower sequence similarity. This increased difficulty may partially explain why PLPL underperforms BindNet on LBA30. The difference between the two splits is further reflected in the performance of our Transformer-based sequence model, which relies strongly on sequence information for binding affinity prediction. As shown in Table~S7 in the Supporting Information, the Transformer model performs poorly on LBA30 but achieves substantially better performance on LBA60. Consequently, incorporating the sequence-based predictions into the consensus model is beneficial for LBA60, where PLPL-Seq achieves strong predictive performance, but provides limited benefit for LBA30, where the sequence model generalizes less effectively.


\paragraph{PLPL performance on CSAR-NRC-HiQ dataset.} We trained our models on the PDBbind v2020 general set and evaluated them on 49 independent CSAR-HiQ complexes. We followed the same experimental design as in \cite{le2026multi}. \autoref{fig:affinity_generalization}d compares correlation and prediction error on this external test set (Table~\ref{tab:csar-hiq}). The PLPL model achieves a PCC of 0.797 and the lowest RMSE of 1.957~kcal/mol, outperforming the sequence-based Transformer model, which achieves a PCC of 0.754 and an RMSE of 2.227~kcal/mol. Their consensus model, PLPL-Seq, achieves the highest PCC of 0.821 among all compared methods \cite{wang2024deeptgin}, while maintaining a low RMSE of 2.019~kcal/mol. In comparison, previously reported methods achieve PCC values ranging from 0.532 to 0.796 and RMSE values ranging from 2.094 to 2.613~kcal/mol. Among those published models, GMI-Score \cite{le2026multi} achieved the highest PCC value of 0.796. PLPL and GMI-Score achieved similar PCCs (0.797 and 0.796, respectively), with RMSEs of 1.957 and 2.321 kcal/mol, respectively.

These results demonstrate the strong generalization capability of PLPL on an independent external dataset. Moreover, the improved correlation achieved by PLPL-Seq suggests that the structure-based PLPL and sequence-based Transformer models capture complementary information relevant to protein--ligand binding affinity prediction. The relatively strong performance of the Transformer model on this external test set may be partly attributed to the large PDBbind-v2020 training set, which contains 18,948 protein--ligand complexes and therefore increases the likelihood that proteins with moderate sequence similarity to those in the 49-complex test set are represented in the training data. This sequence similarity may facilitate the generalization of the sequence-based model to the external test set.

\begin{table}[htbp]
	\centering
	\caption{Predictive performance of different models on the independent CSAR-NRC-HiQ dataset. Performance is evaluated using the Pearson correlation coefficient (PCC) and root-mean-square error (RMSE, kcal/mol). The results of the compared methods are taken from~\cite{xia2023leveraging}. PLPL-Seq, PLPL, and Transformer are three models we developed in this work.}
	\label{tab:csar-hiq}
	\begin{tabular}{lcc}
		\hline
		Model & PCC & RMSE \\
		\hline
		PLPL-Seq   & 0.821 & 2.019 \\
		PLPL       & 0.797 & 1.957 \\
		GMI-Score \cite{le2026multi} & 0.796 & 2.321 \\
		Transformer   & 0.754 & 2.227 \\
		EGNA~\cite{xia2023leveraging}  & 0.750 & 2.094 \\
		KDEEP~\cite{jimenez2018k} & 0.710 & 2.222 \\
		BAPA~\cite{seo2021binding}  & 0.669 & 2.318 \\
		OnionNet~\cite{zheng2019onionnet} & 0.661 & 2.337 \\
		PAfnucy~\cite{stepniewska2018development}  & 0.620 & 2.591 \\
		RF-Score v3~\cite{wang2017feature} & 0.532 & 2.613 \\
		\hline
	\end{tabular}
\end{table}

\section{Methods} \label{sec:method}

\subsection{Persistent local path Laplacian theory}\label{sec:plpl_theory}

The local path Laplacian~\cite{liu2026local} associates a family of self-adjoint operators with a directed graph and a specified vertex. At a focal atom, the first-order operator encodes both the orientations of incident edges and the relations among them induced by directed paths of length two. We extend this construction to a filtration of molecular graphs and characterize the zero and positive eigenvalues of the resulting persistent operators. All chain spaces are real and finite-dimensional in each degree.

\paragraph{Constructing a directed network from a point cloud.}
Let \(V\) be a fixed set of atoms in an element-specific group, with coordinates \(\mathbf{x}_i\in\mathbb{R}^3\) for \(i\in V\). Assign to each atom the ordered pair \(\rho_i=(\chi_i,S_i)\), where \(\chi_i\) is its electronegativity and \(S_i\) is the sum of the electronegativities of its bonded neighbors (Section~\ref{sec:digraphs}). For \(d\geq 0\), define the digraph \(G_d=(V,E_d)\) by
\[
  E_d=\bigl\{(i,j)\in V\times V\mid
    i\ne j,\ \|\mathbf{x}_i-\mathbf{x}_j\|_2\leq d,\ 
    \rho_i\leq_{\mathrm{lex}}\rho_j\bigr\}.
\]
The lexicographic order compares \(\chi_i\) first and \(S_i\) second. Equality of both scores gives two oppositely directed edges. The scores are independent of \(d\). Hence \(E_s\subseteq E_t\) for \(s\leq t\), and any increasing sequence \(d_1<\cdots<d_m\) defines a filtration \(G_{d_1}\subseteq\cdots\subseteq G_{d_m}\).

\paragraph{Local path Laplacian and local path spectra.}
Fix \(G=G_d\) and \(v\in V\). For \(p\geq0\), a regular elementary \(p\)-path is a sequence \(i_0\ldots i_p\) of vertices with \(i_{j-1}\ne i_j\) for \(1\leq j\leq p\). It is \emph{allowed} in \(G\) if every consecutive pair is a directed edge. Nonconsecutive vertices may coincide. Let \(\mathcal R_p(V)\) be the real vector space with the regular elementary paths \(e_{i_0\ldots i_p}\) as an orthonormal basis, and let \(\mathcal A_p(G)\) be the subspace spanned by the allowed paths. Its elements are the allowed \(p\)-chains.

Set \(\mathcal R_{-1}(V)=0\). For \(p\geq 1\), define the linear boundary map \(\partial_p:\mathcal R_p(V)\to\mathcal R_{p-1}(V)\) by
\[
  \partial_p e_{i_0\ldots i_p}
    =\sum_{j=0}^{p}(-1)^j e_{i_0\ldots\widehat{i_j}\ldots i_p},
  \qquad \partial_0=0.
\]
The hat denotes omission, and a term with consecutive equal vertices is zero. On unrestricted paths, the two orders of deleting any pair of vertices have opposite signs, so \(\partial_{p-1}\partial_p=0\). The nonregular paths span a subcomplex. For any fixed pair of equal consecutive vertices, the two terms obtained by deleting one member of the pair cancel, and all other deletions preserve the pair. The identity therefore descends to regular paths.

Deleting an interior vertex can produce a non-allowed path. The boundary-invariant chain spaces are therefore defined by
\[
  \Omega_0(G)=\mathcal A_0(G),\qquad
  \Omega_p(G)=\{c\in\mathcal A_p(G):\partial_p c\in\mathcal A_{p-1}(G)\},
  \quad p\geq 1.
\]
Since \(\partial^2=0\), \(\partial_p\Omega_p(G)\subseteq\Omega_{p-1}(G)\). For distinct vertices \(a,v,w,x\), abbreviate \(e_{avx}\) to \(avx\), and similarly for other paths. If \(avx\) is allowed but \(ax\) is absent, then \(\partial_2(avx)=vx-ax+av\) implies \(avx\notin\Omega_2(G)\). If \(awx\) is also allowed, then \(avx-awx\in\Omega_2(G)\) because the coefficients of \(ax\) cancel.

\emph{Local chain complex and inner product.}
Let \(G-v\) be the subgraph induced by \(V\setminus\{v\}\). The spaces \(\Omega_p(G-v)\) form a subcomplex of \(\Omega_*(G)\). At \(v\), the local chain space and its differential \(\delta_p^d:Q_p^d\to Q_{p-1}^d\) are defined by
\[
  Q_p^d=Q_p(G_d,v)=\Omega_p(G_d)/\Omega_p(G_d-v),\qquad
  \delta_p^d[c]=[\partial_p c].
\]
Here \([c]=c+\Omega_p(G_d-v)\), \(Q_{-1}^d=0\) and \(\delta_0^d=0\). The subcomplex property makes \(\delta_p^d\) well defined, and \(\partial^2=0\) implies \(\delta_p^d\delta_{p+1}^d=0\). The local cycle space, boundary space and homology group are
\[
  Z_p^d=\ker\delta_p^d,\qquad
  D_p^d=\im\delta_{p+1}^d,\qquad
  H_p^d(v)=Z_p^d/D_p^d.
\]
In particular, a chain \(c\in\Omega_p(G_d)\) represents a local cycle if and only if \(\partial_p c\in\Omega_{p-1}(G_d-v)\), where \(\Omega_{-1}=0\). The local Betti number is \(\beta_p(v;d)=\dim H_p^d(v)\).

The inner product on \(Q_p^d\) is induced by the orthogonal decomposition
\[
  \Omega_p(G_d)=\Omega_p(G_d-v)\oplus W_p^d,\qquad
  W_p^d=\Omega_p(G_d)\cap\Omega_p(G_d-v)^\perp .
\]
Let \(\Pi_p^d\) denote orthogonal projection onto \(W_p^d\). Each class \([c]\) has the unique minimum-norm representative \(\Pi_p^d c\). Setting
\(\langle[c],[c']\rangle_{Q_p^d}=\langle\Pi_p^d c,\Pi_p^d c'\rangle\)
identifies \(Q_p^d\) isometrically with \(W_p^d\). Under this identification, the differential is \(\Pi_{p-1}^d\partial_p|_{W_p^d}\).

\emph{Matrix representation.}
For \(p\geq1\), partition the rows of the matrix of \(\partial_p|_{\mathcal A_p(G_d)}\) into blocks \(M_p\) and \(F_p\), indexed by allowed and non-allowed regular \((p-1)\)-paths, respectively. Then \(\Omega_p(G_d)=\ker F_p\). Let the columns of \(C_p\) span \(\Omega_p(G_d-v)\), with zero entries on paths containing \(v\). Choose \(U_p\) with orthonormal columns spanning \(W_p^d\), and set \(U_0=e_v\). In these bases,
\[
  W_p^d=\ker F_p\cap\ker C_p^{\mathsf T},
  \qquad B_p(d)=U_{p-1}^{\mathsf T}M_pU_p .
\]
The constraint \(F_pU_p=0\) enforces boundary invariance before projection. Each column of \(B_p(d)\) gives the local boundary of a basis chain, and \(B_p(d)B_{p+1}(d)=0\).

For a linear map \(T\) between local chain spaces, its adjoint \(T^*\) is characterized by \(\langle Tx,y\rangle=\langle x,T^*y\rangle\) in the quotient inner products. For \(p\geq0\), the local path Laplacian on \(Q_p^d\) and its matrix in the above orthonormal bases are
\begin{equation}\label{eq:plpl-local}
 \begin{aligned}
  \mathcal L_p(v;d)&=(\delta_p^d)^*\delta_p^d
                   +\delta_{p+1}^d(\delta_{p+1}^d)^*,\\
  L_p(v;d)&=B_p(d)^{\mathsf T}B_p(d)
            +B_{p+1}(d)B_{p+1}(d)^{\mathsf T}.
 \end{aligned}
\end{equation}
We set \(B_0(d)=0\). The eigenvalues of \(L_p(v;d)\), counted with multiplicity, form the local path spectrum. Changing orthonormal bases preserves this spectrum by orthogonal similarity. In arbitrary bases with Gram matrices \(K_p\) and \(K_{p-1}\), the adjoint of a differential with matrix \(B_p\) has matrix \(K_p^{-1}B_p^{\mathsf T}K_{p-1}\).

For \(k=\deg^-(v)+\deg^+(v)\), \(Q_0^d\) is spanned by \([v]\) and \(Q_1^d\) has the \(k\) incident directed edges as an orthonormal basis. In this basis \(B_1(d)\) has entry \(+1\) for each incoming edge and \(-1\) for each outgoing edge. Consequently, \(L_0(v;d)=(k)\), and \(\beta_0(v;d)\) equals one if \(k=0\) and zero otherwise. The \(k\times k\) matrix \(L_1(v;d)\) also depends on the local boundaries of invariant \(2\)-chains through \(B_2(d)B_2(d)^{\mathsf T}\).

\paragraph{Persistent local path spectral analysis.}
We adapt the persistent Laplacian construction~\cite{memoli2022persistent,wang2023persistent,liu2024algebraic} to track local homology classes at \(v\) as the distance threshold increases from \(s\) to \(t\geq s\). The inclusion \(G_s\subseteq G_t\) induces an injection \(J:Q_p^s\to Q_p^t\), \([c]_s\mapsto[c]_t\). We retain \(B_p(s)\) and restrict \(\delta_{p+1}^t\) to chains whose boundaries lie in \(\im J\). Let \(B_{p+1}^{s,t}\) represent this restricted map followed by \(J^{-1}\) in orthonormal bases of the restricted domain and \(Q_p^s\). The persistent local path Laplacian on \(Q_p^s\) is
\begin{equation}\label{eq:plpl-persistent}
  L_p^{s,t}(v)=B_p(s)^{\mathsf T}B_p(s)
  +B_{p+1}^{s,t}\bigl(B_{p+1}^{s,t}\bigr)^{\mathsf T}.
\end{equation}
The multiplicity of zero equals the persistent local Betti number
\(\beta_p^{s,t}(v)=\dim H_p^{s,t}(v)\), where \(H_p^{s,t}(v)=\im\bigl(H_p^s(v)\to H_p^t(v)\bigr)\) under inclusion. The positive eigenvalues are the squares of the nonzero singular values of \(B_p(s)\) and \(B_{p+1}^{s,t}\), counted with multiplicity.

For affinity prediction, we use \(L_p^{d,d}(v)=L_p(v;d)\) for \(p=0,1\) at \(d=2.0,2.5,\ldots,6.0~\text{\AA}\). At each threshold, we record the local Betti number and eight statistics of the positive eigenvalues for each atom and degree (Figure~\ref{Fig:concepts}d,e).

\begin{figure}[!htb]
    \centering
    \captionsetup{font=small}
    \includegraphics[width=0.97\linewidth]{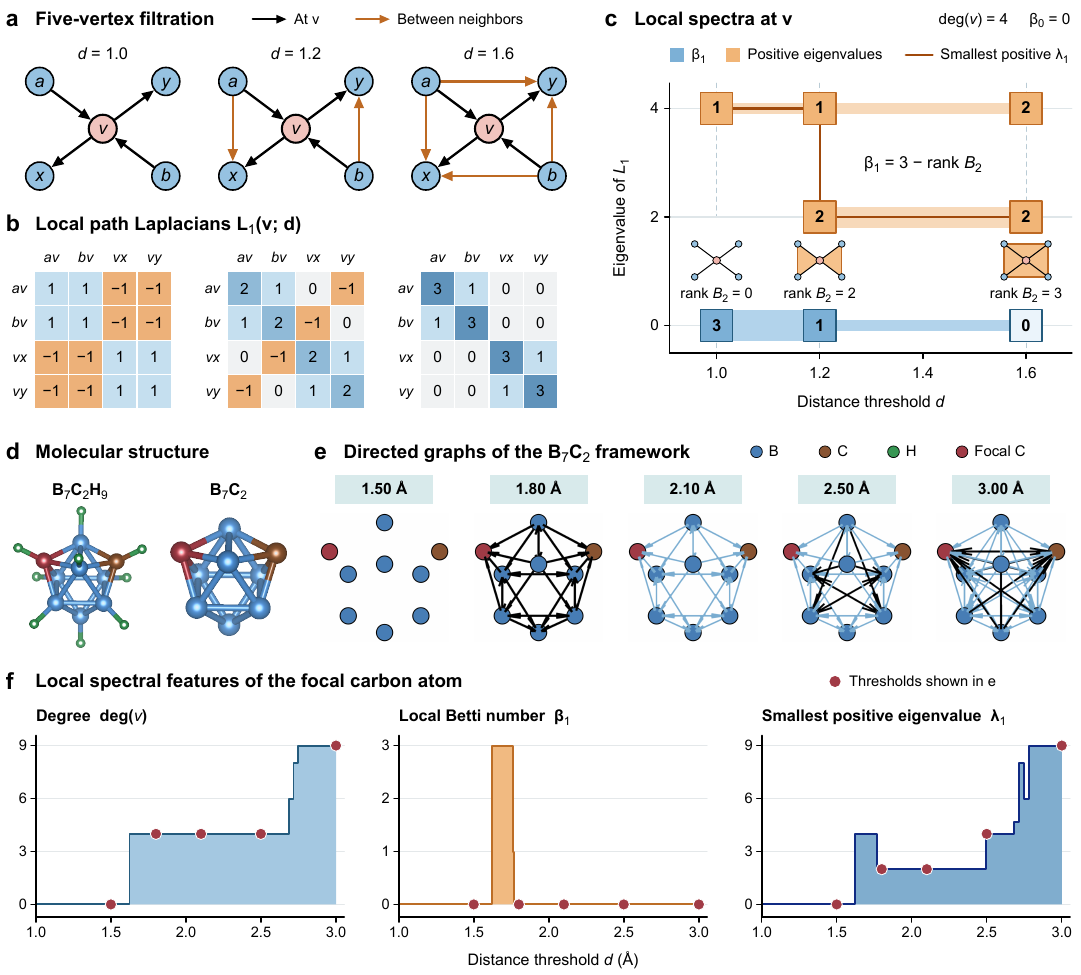}
    \caption{Local path spectra at a fixed vertex. \textbf{a,} Five vertices at three distance thresholds (arbitrary units).
    \textbf{b,} Each matrix corresponds to the graph above it, with \(av\) denoting \(a\to v\).
    \textbf{c,} Square labels and band thicknesses give multiplicities. Shaded triangles contribute columns to \(B_2\).
    \textbf{d,} \(\mathrm{B}_7\mathrm{C}_2\mathrm{H}_9\) with and without hydrogen atoms.
    \textbf{e,} New edges are black and earlier edges are light blue.
    \textbf{f,} Local features of the red carbon atom. In \textbf{c} and \textbf{f}, \(\lambda_1\) is the smallest positive eigenvalue of \(L_1\), shown as zero if none exists.}
    \label{fig:local_path_example}
\end{figure}

\paragraph{Examples and computation.}
In Figure~\ref{fig:local_path_example}a, \(v\) is the center of a \(1.6\times1.2\) rectangle. For \(d=1.0,1.2,1.6\), the ordered incident edges are \(av,bv,vx,vy\), giving \(B_1=(1,1,-1,-1)\) and \(L_0=(4)\). At \(d=1.0\), the four two-step paths have distinct missing shortcuts, so the boundary constraints force all four coefficients to vanish.

At \(d=1.2\), \(ax\) and \(by\) enter. In the orthonormal basis \([avx],[bvy]\) of \(Q_2^d\), we obtain
\[
  B_2(1.2)=\begin{pmatrix}1&0\\0&1\\1&0\\0&1\end{pmatrix},
  \qquad
  L_1(v;1.2)=\begin{pmatrix}
    2&1&0&-1\\ 1&2&-1&0\\ 0&-1&2&1\\ -1&0&1&2
  \end{pmatrix}.
\]
At \(d=1.6\), the edges \(ay\) and \(bx\) make \(avy\) and \(bvx\) boundary-invariant. They add columns \(c_3=(1,0,0,1)^{\mathsf T}\) and \(c_4=(0,1,1,0)^{\mathsf T}\) to \(B_2(1.2)=(c_1,c_2)\). Since \(c_1+c_2=c_3+c_4\) and \(c_1,c_2,c_3\) are independent, the successive ranks of \(B_2\) are \(0,2,3\). Thus \(\beta_1(v;d)=3-\rank B_2(d)\) takes the values \(3,1,0\). The spectra of \(L_1\) are \((0,0,0,4)\), \((0,2,2,4)\) and \((2,2,4,4)\) (Figure~\ref{fig:local_path_example}b,c).

The incident edges are fixed, so \(L_1^{s,t}(v)=L_1(v;t)\) for these thresholds. Thus \(\beta_1^{1.0,1.2}(v)=1\) and \(\beta_1^{1.0,1.6}(v)=0\). The class of \([av]+[vy]\) spans \(H_1^{1.0,1.2}(v)\) since \(c_3\notin\operatorname{span}\{c_1,c_2\}\). At \(d=1.6\) the cycle is the local boundary of \([avy]\).

For the \(\mathrm{B}_7\mathrm{C}_2\) framework of \(\mathrm{B}_7\mathrm{C}_2\mathrm{H}_9\) (Figure~\ref{fig:local_path_example}d--f), the focal carbon has four incoming edges and \(\beta_0=\beta_1=0\) at both \(1.80\) and \(2.50~\text{\AA}\). Additional boron--boron contacts modify the upper term of \(L_1\), increasing its smallest positive eigenvalue from \(2\) to \(4\) while preserving both local Betti numbers.

\subsection{Molecular featurization via persistent local path Laplacian}

 We aim to develop a holistic representation of protein--ligand complexes that captures both local atomic environments and interactions across the protein--ligand binding interface. Since molecular recognition and binding are governed by chemically diverse interactions, including hydrogen bonding, electrostatic interactions, van der Waals forces, and hydrophobic interactions, we combine our local path Laplacian framework with an element-specific strategy \cite{cang2017topologynet}.
 
 \paragraph{Local path Laplacian-based protein-ligand descriptors.}  We first partition atoms according to their element types. The four most common elements in proteins are \(\{\mathrm{C},\mathrm{N},\mathrm{O},\mathrm{S}\}\), whereas ligands commonly contain nine elements, \(\{\mathrm{C},\mathrm{N},\mathrm{O},\mathrm{S},\mathrm{P},\mathrm{F},\mathrm{Cl},\mathrm{Br},\mathrm{I}\}\), yielding \(4\times9=36\) possible protein--ligand element pairs. Protein atoms within 12~\AA{} of the ligand are retained to define the protein-ligand binding pocket. For each of the 36 element pairs, we construct directed graphs at multiple distance thresholds. Two atoms are connected when their Euclidean distance is within the prescribed threshold, and the edge orientation is determined by their electronegativities. \autoref{fig:local_path_example} shows how the directed graphs change as the distance threshold increases. The use of multiple distance thresholds allows local atomic environments to be characterized at different spatial scales. At each distance threshold from 2.0 to 6.0~\AA{} in 0.5~\AA{} increments, the graph for each channel allows edges between protein and ligand atoms as well as edges within the protein and within the ligand. Edge directions follow electronegativity-based scores, with ties represented by edges in both directions.  For each atom \(v\), we construct its local path complex and compute the zeroth- and first-order local path Laplacians, \(L_0^{d,d}(v)\) and \(L_1^{d,d}(v)\). The \(L_0^{d,d}(v)\) Laplacian primarily characterizes the local edge-degree information of \(v\), whereas the \(L_1^{d,d}(v)\) spectrum captures richer information about the organization of directed paths in its local neighborhood. From each spectrum, we extract nine descriptors: the multiplicity of the zero eigenvalue (local Betti number), the number of nonzero eigenvalues, and the minimum, maximum, mean, standard deviation, sum, median, and sum of squares of the nonzero eigenvalues. For each element pair and distance threshold, we pool the spectral statistics separately over protein and ligand atoms to better characterize the binding pocket, computing both sums and means. We concatenate these features to represent each protein--ligand complex.
 
 \paragraph{Ligand-specific descriptors.}
We further characterize the internal structure of each ligand using local path Laplacian descriptors. Atoms in a ligand molecule are grouped into 13 element-specific subsets: $\{\mathrm{C}\}$, $\{\mathrm{N}\}$, $\{\mathrm{O}\}$, $\{\mathrm{S}\}$, $\{\mathrm{C,N}\}$, $\{\mathrm{C,O}\}$, $\{\mathrm{C,S}\}$, $\{\mathrm{N,O}\}$, $\{\mathrm{N,S}\}$, $\{\mathrm{O,S}\}$, $\{\mathrm{N,P}\}$, $\{\mathrm{F,Cl,Br,I}\}$, and $\{\mathrm{C,O,N,S,F,P,Cl,Br,I}\}$. For each element-specific subset, directed graphs are constructed using distance thresholds ranging from 2.0 to 6.0~\AA{} in increments of 0.5~\AA{}. At each distance threshold, the same atom-centered \(L_0^{d,d}(v)\) and \(L_1^{d,d}(v)\) spectral descriptors are computed and aggregated over all atoms in the subset using their sums and means. Finally, the ligand-specific descriptors are concatenated with the protein--ligand complex descriptors to further boost the binding affinity predictions.

 \subsection{Edge directions in molecular digraphs}\label{sec:digraphs}
The orientation of each edge is determined by the electronegativity 
values and local bonding environments of the corresponding atoms. 
Let $v_i$ and $v_j$ denote two interacting atoms with electronegativity 
values $\chi_i$ and $\chi_j$, respectively. When $\chi_i < \chi_j$, 
the edge is directed from $v_i$ to $v_j$, reflecting the tendency 
of electron density to shift toward the more electronegative atom. 
When $\chi_i > \chi_j$, the edge is directed in the opposite direction. 
For atoms with identical electronegativity values, their local bonding 
environments are considered to determine the edge orientation. 
Specifically, the cumulative electronegativity of the bonded neighbors 
of atom $v_i$ is defined as
\begin{equation}
	S_i = \sum_{v_k \in \mathcal{N}_b(v_i)} \chi_k,
\end{equation}
where $\mathcal{N}_b(v_i)$ denotes the set of atoms bonded to $v_i$, 
identified using element-specific bond-length thresholds. Accordingly, 
the set of directed edges between $v_i$ and $v_j$ is defined as
\begin{equation}
	E_{ij} =
	\begin{cases}
		\{(v_i,v_j)\}, & \chi_i < \chi_j, \\
		\{(v_j,v_i)\}, & \chi_i > \chi_j, \\
		\{(v_i,v_j)\}, & \chi_i = \chi_j,\ S_i < S_j, \\
		\{(v_j,v_i)\}, & \chi_i = \chi_j,\ S_i > S_j, \\
		\{(v_i,v_j),(v_j,v_i)\}, & \chi_i = \chi_j,\ S_i = S_j.
	\end{cases}
\end{equation}
In the last case, bidirectional edges are introduced to represent 
the absence of a preferred interaction direction. This construction 
incorporates atomic electronegativity and local chemical environments 
into the directed graph, providing a chemically informed representation 
of molecular interactions.

 \subsection{Natural language processing (NLP) molecular descriptors}

We employed two pretrained transformer-based molecular models to generate descriptors for protein amino acid sequences and ligand SMILES strings, which were subsequently combined to represent each protein–ligand complex. For the protein component, we used ESM-2 (checkpoint \texttt{esm2\_\allowbreak t33\_\allowbreak 650M\_\allowbreak UR50D})~\cite{lin2023evolutionary} to generate contextual embeddings from amino acid sequences. The resulting ESM-2 representation consisted of 1,280 features for each protein. For the ligand component, chemical information was encoded from SMILES strings using a pretrained molecular language model \cite{chen2021extracting}, yielding 512 features for each ligand. The protein sequence and ligand SMILES representations were then concatenated to construct a 1,792-dimensional feature vector for each protein–ligand complex. These integrated representations were used as input features for machine-learning models to predict protein–ligand binding affinity.

\subsection{Construction of machine learning models}

To construct our predictive models, we combine the Gradient Boosting Decision Tree (GBDT) algorithm with our molecular features. Both the persistent local path Laplacian-derived structural features and Transformer-generated sequence features are independently used as inputs to train GBDT regressors. The specific hyperparameter settings employed in our experiments are summarized in \autoref{table:GBDT-parameters}. The formulations of the two evaluation indicators including PCC and RMSE are given in Section~3 in the Supporting Information.

\begin{table}[htb!]
	\small
	\centering
	\begin{tabular}{c c c  c }
		\hline
		No. of estimators &  Max depth & Min. sample split & Learning rate\\
		30000 & 7 &5 & 0.002\\
		\hline
		Max features & Subsample size & Repetition &\\
		Square root & 0.8&  10 times & \\
		\hline
	\end{tabular}
	\caption{Hyperparameters used to train the gradient boosting regressors.}
	\label{table:GBDT-parameters}
\end{table}

\section{Discussion}


\paragraph{Impact of upper distance thresholds on PLPL binding affinity predictions.}
The distance threshold determines the spatial range over which atomic pairs are connected in the directed graphs used to construct the PLPL representation for protein--ligand complexes. To determine an appropriate distance threshold, we systematically evaluated the predictive performance of the PLPL model using upper distance thresholds ranging from 4 to 9~\AA{} on the PDBbind-v2007, PDBbind-v2013, and PDBbind-v2016 benchmark datasets. We compare PLPL models trained with complex descriptors alone or with both complex and ligand descriptors.

\begin{figure}[p]
    \centering
    \captionsetup{font=small}
    \includegraphics[width=\linewidth]{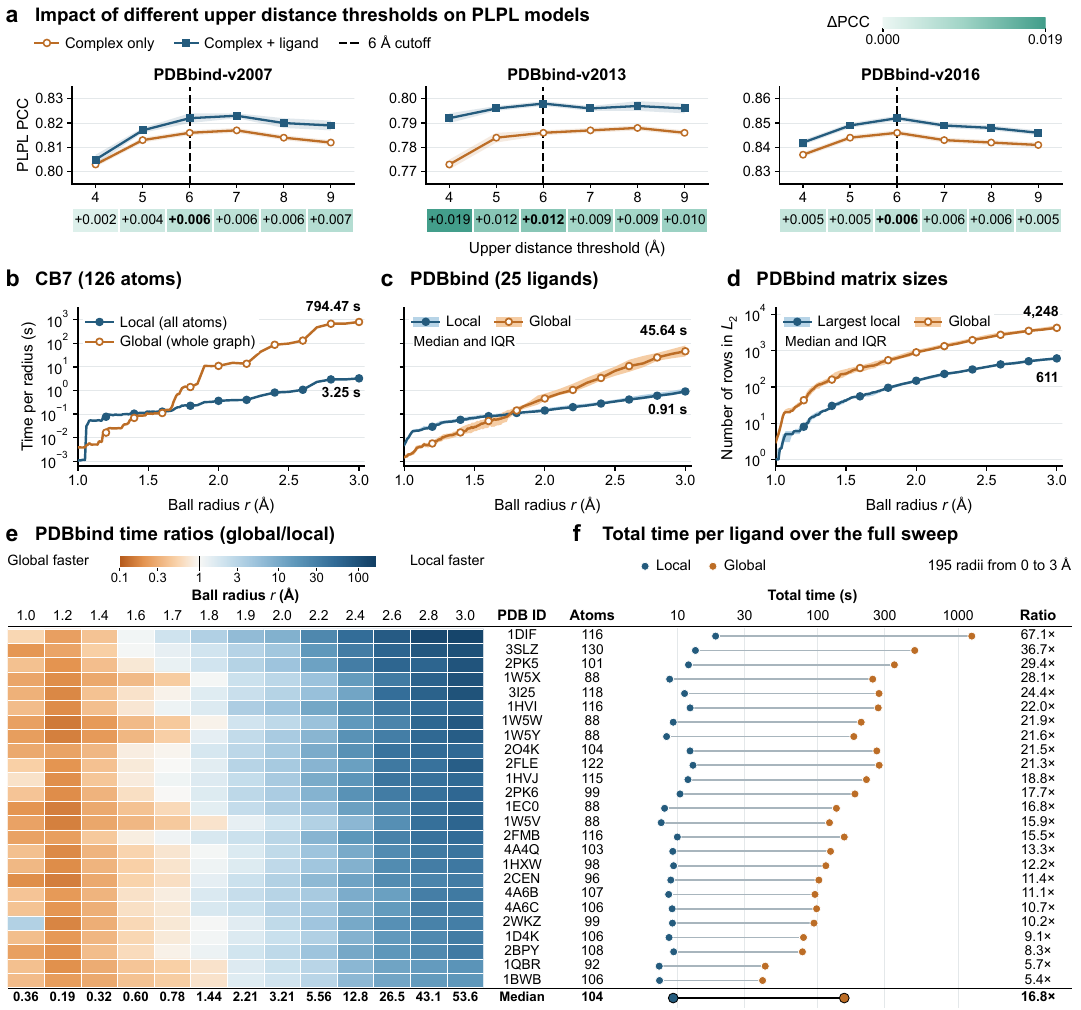}
    \caption{\textbf{Distance thresholds, computational cost and binding affinity prediction.}
    \textbf{a,} PLPL performance on three PDBbind core sets using complex features alone (orange) or with ligand features (blue). Curves and bands show mean PCC and \(\pm 1\) sample standard deviation over ten runs. Strips show the PCC gain from adding ligand features. Dashed lines mark \(6~\text{\AA}\).
    \textbf{b,c,} Computation times for CB7 and 25 PDBbind ligands, respectively, at a distance cutoff of \(2r\). In degrees 0--2, the local routine finds the smallest positive eigenvalue at each atom and the global routine computes the full spectrum.
    \textbf{d,} Row counts for the largest local \(L_2\) and the global \(L_2\) of each ligand. Lines and bands in \textbf{c,d} show medians and interquartile ranges.
    \textbf{e,} Global time divided by local time. Blue indicates faster local computation.
    \textbf{f,} Times summed over 195 radii per ligand. Rows in \textbf{e,f} are sorted by the ratio of these totals. The last row shows column medians.}
    \label{fig:path_spectrum_timing}
\end{figure}

As shown in \autoref{fig:path_spectrum_timing}a, increasing the distance threshold from 4 to 6~\AA{} consistently improves predictive performance across all three datasets when we use the concatenation of protein-ligand complex features and ligand features, with the PCC values shown on the blue curves. For PDBbind-v2007, the PCC increases from 0.805 at 4~\AA{} to 0.822 at 6~\AA{}, and reaches its maximum of 0.823 at 7~\AA{}. The RMSE decreases from 2.027 at 4~\AA{} to 1.956 at 6~\AA{}, with the lowest value of 1.939 obtained at 7 and 9~\AA{}. For PDBbind-v2013, the PCC increases from 0.792 at 4~\AA{} to its maximum of 0.798 at 6~\AA{}, while the RMSE decreases from 1.988 to 1.969 over the same range and reaches its minimum of 1.963 at 8~\AA{}. For PDBbind-v2016, both metrics achieve their best performance at 6~\AA{}, with a PCC of 0.852 and an RMSE of 1.676. Beyond 6~\AA{}, the PCC gradually decreases and the RMSE generally increases. 

Although the optimal distance threshold varies slightly across the three datasets and evaluation metrics, 6~\AA{} provides consistently strong performance. It achieves the best PCC on PDBbind-v2013 and the best PCC and RMSE on PDBbind-v2016, while remaining very close to the optimal performance on PDBbind-v2007. These results indicate that 6~\AA{} provides a robust distance threshold across different benchmark datasets. We observe similar trends in PCC when using only the complex descriptors.

The concatenation of protein-ligand complex features and ligand features benefits machine learning performance. As shown in \autoref{fig:path_spectrum_timing}a, the PCCs obtained by adding ligand descriptors are consistently higher than those obtained using only the complex descriptors. At the 6~\AA{} threshold used in the benchmark comparison, the increases are 0.006 on v2007, 0.012 on v2013, and 0.006 on v2016. Tables~S1 and~S3 in the Supporting Information report the PCC values at all thresholds, and Tables~S2 and~S4 in the Supporting Information report the corresponding RMSE values.

The model's predictive performance depends on the distance thresholds for constructing the local directed graphs. A small distance threshold may exclude relevant atomic interactions and structural information, whereas an excessively large threshold may introduce more distant atomic relationships that contribute less to binding affinity prediction and potentially dilute informative local interaction patterns. Based on the overall results across the three benchmark datasets, we use 6~\AA{} as the distance threshold for PLPL models, providing a favorable balance between predictive performance, robustness across datasets, and computational efficiency.

\paragraph{Computational complexity analysis.} Our persistent local path Laplacian (PLPL) framework captures both local and global structural information in point-cloud data through spectral analysis. For each point in a point cloud, we construct local path Laplacian matrices from its surrounding neighborhood. A related approach, the persistent path Laplacian (PLP), was introduced in \cite{wang2023persistent}, where path Laplacian matrices are constructed from the entire point cloud. In contrast, PLPL restricts the computation to local neighborhoods, substantially reducing the size of the resulting matrices and, consequently, the computational cost.

For example, for an atom with \(k\) incident directed edges, the local \(L_0^{d,d}(v)\) is a scalar, whereas \(L_1^{d,d}(v)\) is a \(k\times k\) matrix. Once the matrix has been assembled, a dense eigensolver requires \(O(k^3)\) time to compute the full spectrum of \(L_1^{d,d}(v)\). Moreover, matrix assembly requires only the subgraph induced by atoms within two graph steps of the focal atom, where graph steps are counted irrespective of edge direction~\cite{liu2026local}. Thus, the computational cost is governed primarily by the size of the local neighborhood rather than that of the entire molecular graph.

To evaluate the computational efficiency of PLPL relative to a global path Laplacian calculation, we benchmarked cucurbit[7]uril (CB7) and 25 PDBbind ligands containing 88--130 atoms (\mbox{Figure~\ref{fig:path_spectrum_timing}b--f}). For this timing experiment, atoms within a distance of \(2r\) were connected only when their electronegativities differed, with each edge directed toward the more electronegative atom. In dimensions \(0\), \(1\), and \(2\), the local routine extracted the smallest positive eigenvalue at each atom, whereas the global routine computed the full spectrum of the corresponding molecular graph. If no positive eigenvalue existed, the local routine returned zero. We timed path construction, matrix assembly and spectral calculations, excluding graph construction and file operations. A ball radius of \(3~\text{\AA}\) in the timing experiment corresponds to a pairwise distance cutoff of \(6~\text{\AA}\). For CB7, we averaged the two measurements per method at each sampled radius from \(2.5\) to \(3~\text{\AA}\).

For CB7 at \(r=3~\text{\AA}\), the local calculation required only \(3.25\)~s, compared with \(794.47\)~s for the global calculation (Figure~\ref{fig:path_spectrum_timing}b). Across the 25 ligands, the median computation time of the global approach increased much more rapidly with radius than that of the local approach (Figure~\ref{fig:path_spectrum_timing}c). At \(r=3~\text{\AA}\), the median number of rows in the largest local \(L_2\) matrix for each ligand was \(611\), compared with \(4{,}248\) rows in the corresponding global \(L_2\) matrix (Figure~\ref{fig:path_spectrum_timing}d). At the relatively small radius of \(r=1.2~\text{\AA}\), the global routine was faster for all 25 ligands. However, the local routine was faster for every ligand at all sampled radii from \(1.9\) to \(3~\text{\AA}\) (Figure~\ref{fig:path_spectrum_timing}e). At \(r=3~\text{\AA}\), the median ratio of global to local computation time reached \(53.6\). When computation times were accumulated over all 195 radii for each ligand, the median global-to-local time ratio was \(16.8\) (Figure~\ref{fig:path_spectrum_timing}e,f).

The local calculations were faster at larger radii, where the graphs were denser. The timing comparison reflects both the matrix sizes and the different spectral outputs requested from the two routines. The affinity experiments show that PLPL captures structural information useful for predicting protein--ligand binding. More broadly, the PLPL framework can be extended to other molecular systems, including protein--protein and protein--nucleic acid interactions, small molecules, and materials. Its combination of computational efficiency, multiscale structural characterization, and local spectral information makes PLPL a promising framework for biomolecular and materials applications.

\clearpage

 \section*{Data and Software Availability}
  
  The data and code needed to reproduce the results are available in the \href{https://github.com/hfeng2uncc/PLPL.git}{PLPL repository}. The PDBbind datasets are available at \url{https://www.pdbbind-plus.org.cn/}.

 \section*{Supporting Information}  
Additional results for the three protein--ligand binding affinity prediction datasets; details of the Transformer-based protein language model and small-molecule language model; and definitions of the evaluation metrics.

\section*{Acknowledgments}
This work was supported in part by the Natural Science Foundation of China (NSFC Grant No.~12401080), the Scientific Research Foundation of Chongqing University of Technology, and a start-up grant from the University of North Carolina at Charlotte.

\section*{Declaration of AI use}
The main ideas and methods of this paper originated with the authors. AI tools (including Codex, ChatGPT, and Astra 6.2) assisted in developing code and figures, and refining the language.


\end{document}